# Combined Function Double Aperture HTS Magnet for Persistent Current Operation

Vladimir Kashikhin

***Abstract* - Fermilab has designed and tested single aperture HTS dipole magnets that work in persistent current mode at liquid nitrogen temperature. These iron-dominated magnets generate very stable fields without power supplies; they are energized by an external electrical or mechanical source, which is then disconnected. Future lepton colliders need double aperture, low-field, iron dominated magnets, and HTS magnets can replace room temperature ones and save megawatts of power. This paper proposes an HTS double aperture combined function magnet (DCFM) for the FCC-ee arcs: 24 m long, with a 57 mT dipole field and a 1.29 T/m gradient in 84 mm apertures. It cuts the iron mass by 42% and substantially reduces the 35.9 MW maximum resistive power. After refrigeration and run plan weighting, the net electricity saving is 16.1 MW. An inner copper coil or a removable Magnetizer can energize the magnets one by one.**

## I. INTRODUCTION

CIRCULAR electron accelerators have been used for many decades. LEP at CERN [1] used about 5,800 iron-core electromagnets. The planned future lepton collider at CERN, FCC [2] – [7], is expected to occupy a newly constructed tunnel with a circumference of 91 km. The primary objective of this study is to demonstrate the feasibility of replacing conventional resistive magnets with high temperature superconducting (HTS) magnets in order to significantly decrease the electrical power requirements of future accelerator facilities. Recent progress in HTS magnets [8] – [18] offers an alternative to resistive technologies, but their initial cost is higher. A magnet that produces a steady field can operate in persistent current mode. In this approach, the current circulating in the HTS winding is initially induced by a resistive excitation coil and then maintained without continuous power input. Because the resistive coil is energized only briefly, overall operating costs can be greatly reduced. Several prototype magnets based on this concept have already been designed, fabricated, and tested at Fermilab [9] – [14]. They were tested at 77 K in liquid nitrogen. This paper proposes a novel configuration that combines dipole and quadrupole magnets in one double aperture magnet. It also investigates the possibility of mechanical energy transfer to HTS coils operating in persistent current mode. The closest earlier proposal, a HTS superferric combined function magnet [8], uses a dodecapolar yoke with HTS racetrack coils at 30 K and external power supplies. The DCFM has two apertures, for the positron and electron beams, works at 77 K in persistent current mode, and is energized either electrically by an inner copper coil or mechanically by a Magnetizer.

V. Kashikhin is with the Fermi National Accelerator Laboratory, P.O. 500, Batavia, IL 60510, USA (e-mail: kash@fnal.gov).

## II. LEPTON COLLIDER STORAGE RING MAGNETS

Particle accelerators use two types of beam optics: separate function magnets (dipoles and quadrupoles) and combined function magnets, in which the combined dipole and quadrupole field is formed by iron poles. For the FCC-ee storage ring, separate function magnets with double apertures were proposed in [2]. The magnet parameters specified there are shown in Table I.

TABLE I

| Parameters | Units | Dipole | Quadrupole |
|---|---|---|---|
| **Electron Beam Energy** | GeV | 45.6 ÷ 182.5 | |
| **Dipole field** | mT | 57 | - |
| **Quadrupole gradient** | T/m | - | 10 |
| **Number of magnets** | | 2900 | 2900 |
| **Magnet aperture diameter** | mm | 84 | |
| **Magnet length** | m | 24 | 3.1 |
| **Beam separation** | mm | 300 | |
| **Field quality in Ø 20 mm** | % | ± 0.01 | |
| **Integrated field/magnet** | T-m (T) | 1.368 | 31 |
| **Winding ampere-turns** | A-turns | 3800 | 28440 |
| **Al coil current density** | $A/mm^2$ | 0.79 | 2.1 |
| **Maximum total power** | MW | 13.3 | 22.6 |
| **Outer dimension height** | mm | 136 | 500 |
| **Outer dimension width** | mm | 450 | 500 |
| **Iron mass/ring** | ton | 15242 | 12760 |

However, combined function dipoles are a well-known means of controlling the equilibrium horizontal emittance, momentum compaction factor, etc., by changing the damping partition number [3]. In addition, using the 4.5 m freed space could be used for multipole correctors.

It is therefore very attractive to combine dipole and quadrupole magnets in one double aperture combined function magnet. Various beam optics configurations with nested multipole magnets were investigated [4] – [8]. Such magnets could reduce the electrical energy consumption of the storage-ring magnet system by about a factor of two, and much more if the coils are superconducting. Fig. 1 shows the DCFM concept with combined dipole and quadrupole field. Because the beam center is shifted horizontally, the magnet dimensions can be substantially reduced by adding neutral poles.

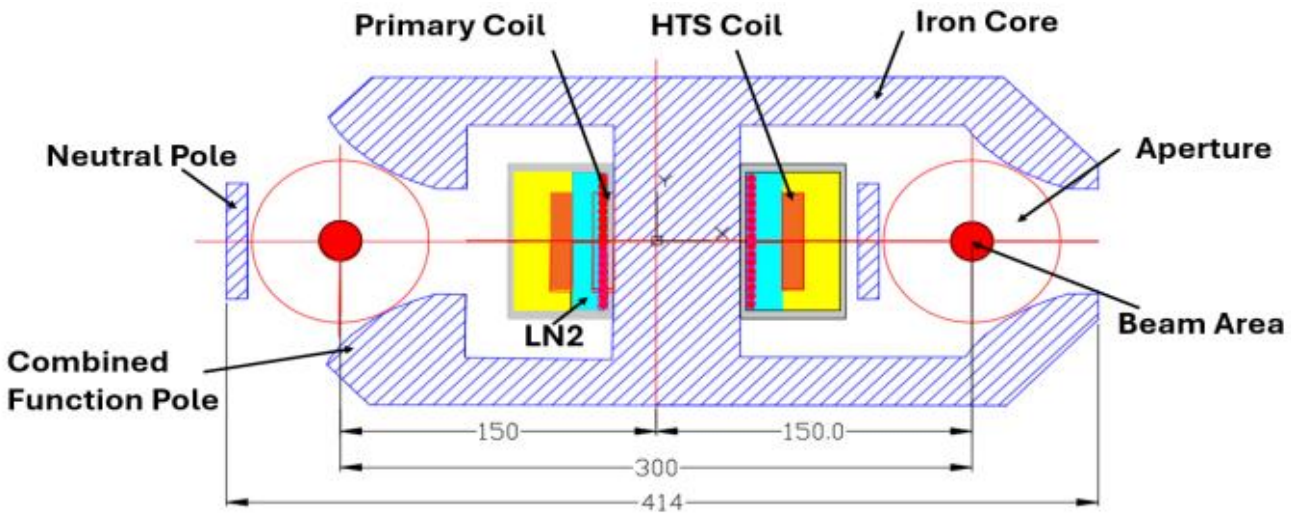

**Fig. 1.** The double aperture DCFM cross-section.

The magnetic field in both apertures has the same polarity and positive field gradient, providing bending and focusing for both the electron and positron beams. The HTS DCFM parameters are shown in Table II. The apertures are obtained by a shift, not a mirror, so both have the same dipole polarity and gradient sign; the counter-rotating beams of opposite charge are bent and focused in the same way.

TABLE II

| Parameters | Units | HTS DCFM |
| --- | --- | --- |
| **Electron Beam Energy** | GeV | 45.6 ÷ 182.5 |
| **Dipole field** | mT | 57 |
| **Quadrupole gradient** | T/m | 1.29 |
| **Number of magnets** | | 2900 |
| **Magnet aperture diameter** | mm | 84 |
| **Magnet length** | m | 24 |
| **Beam separation** | mm | 300 |
| **Field quality in Ø 20 mm** | % | ± 0.01 |
| **Integrated dipole/quadrupole** | T-m/T | 1.368/31 |
| **Winding peak ampere-turns** | A-turns | 4500 |
| **Outer dimension width x height** | mm | 414x170 |
| **Iron mass/ring** | ton | 16145 |

The defocusing magnet could be obtained by a 180° rotation of the focusing magnet about the Z-axis or *Y*-axis, as shown in Fig. 2. The dipole field polarity should stay the same, provided by the corresponding current direction, but the field gradient changes sign.

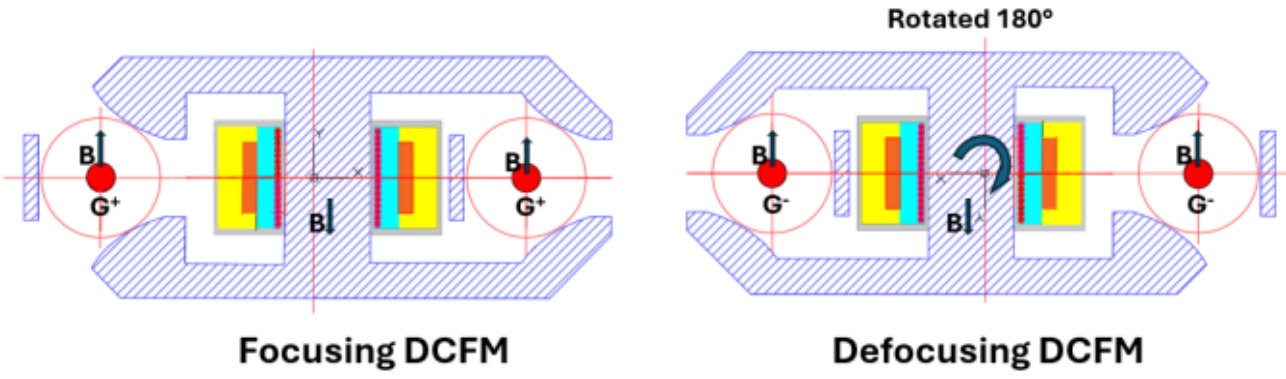

**Fig. 2.** Focusing and defocusing magnets, ***B*** – flux density, ***G*** – field gradient.

For a rotation about the Y-axis, the dipole polarity is preserved and only the gradient changes sign, so the focusing and defocusing magnets are identical, with the same current direction in the coils. For a rotation about the Z-axis, both the dipole field and the gradient change sign, so the coil current must be reversed to restore the dipole polarity.

## III. HTS DCFM MAGNETIC FIELD

In general, the magnetic field in the apertures is formed by hyperbolic pole profiles with neutral poles:

$$Xp \cdot Yp = a^2/2, \tag{1}$$

where $Xp$, $Yp$ – pole profile coordinates, $a$ – quadrupole aperture radius.

The required vertical gap is achieved at $a$=71.1 mm. If the DCFM is 24 m long (see Table II), the added quadrupole gradient $G$ will be only:

$$G = 31 \text{ T}/ 24 \text{ m} = 1.292 \text{ T/m}. \tag{2}$$

For this gradient and the $Byo$= 57 mT dipole field in the beam center, the aperture center should be shifted horizontally from the quadrupole center (zero-field point) by the distance:

$$Xo = Byo/G = 57 \text{ mT}/1.292 \text{ T/m} = 44.1 \text{ mm}. \tag{3}$$

For the preliminary field analysis, the pole profile was approximated by an 85 mm radius, as shown in Fig. 3.

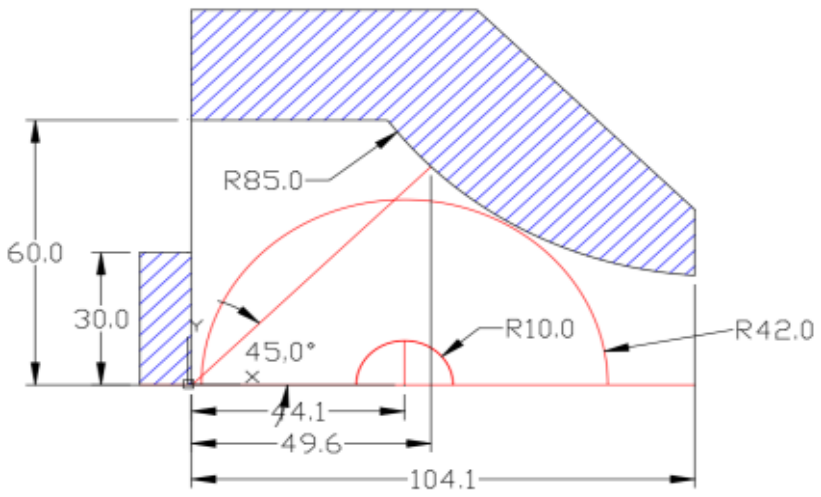

**Fig. 3.** The magnet pole profile geometry.

The left pole could be obtained by shifting it 300 mm to the left of the beam center.

With superconducting magnets, this combination will save 35.9 MW of continuous power for all dipoles and quadrupoles at 182.5 GeV. The extra 4.5 m space previously occupied by quadrupoles and sextupoles could be used for multipole magnets to accommodate various optics scenarios.

The distributed gradient changes the arc optics. Reference [19] proposed variants of CFM beam optics that accommodate all planned operational scenarios. A full optics study is future work.

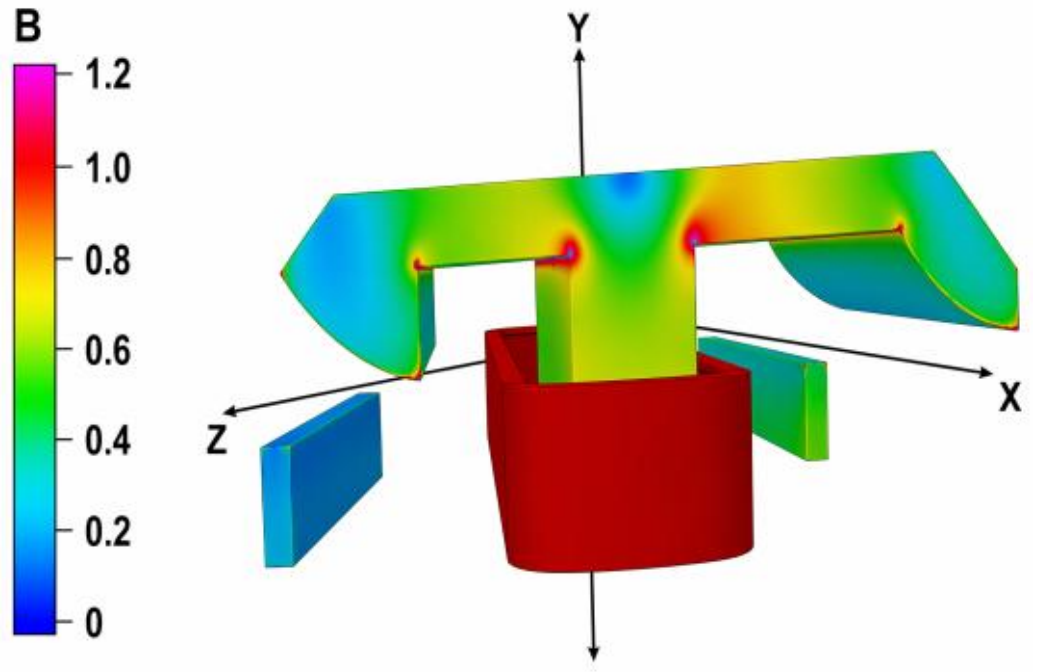

**Fig. 4.** The DCFM magnet 3D field simulation. **B** – flux density in [T].

The magnet iron core is not saturated, with fields below 1.2 T.

Fig. 4 shows the flux density in the yoke. In contrast, in the FCC-ee CDR [2], because the quadrupole is only 3.1 m long with a 10 T/m gradient, the iron is saturated up to 1.6 T.

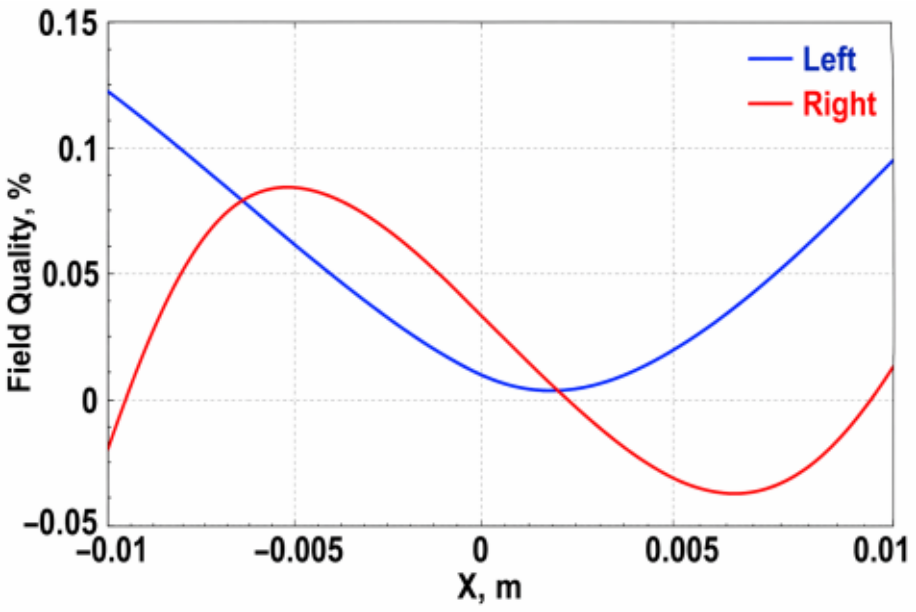

**Fig. 5.** The magnetic field quality for right and left apertures.

The field quality is calculated as:

$$\eta = 10000*((By - G \cdot x)/Byo - 1), \tag{4}$$

where $By$ (T) – vertical field component in the magnet mid-plane, $G$ (T/m) – field gradient, x – horizontal distance from the aperture center, $Byo$ – field in the aperture center. The preliminary magnetic field quality, even without pole optimization by shims, is within 5 units for x = ±10 mm. Of course, the proposed fixed relation between dipole and quadrupole fields must be complemented by rather strong multipole correctors, like those used in the Fermilab Booster [18]. Reaching the ± 0.01 % specification requires further pole profile optimization by shimming.

## IV. MAGNET WITH MAGNETIZER

HTS coils for DCFM magnets could be wound from HTS cable and operated from a power supply in the conventional way. At Fermilab, several HTS models operating in persistent current mode were investigated. Their coils were made from short-circuited HTS tape loops [20]. REBCO tape showed no critical-current change under gamma irradiation at 77 K up to 27.4 MGy [21]. The arc dose from synchrotron radiation is up to about 0.4 MGy per year at $t\bar{t}$ with the planned photon-stopper shielding [22], so this dose limit corresponds to about 68 years of $t\bar{t}$ operation. The organic insulation is therefore more likely to be the limit than the REBCO tape. The HTS coils investigated have no electrical insulation and will be supported inside the cryostat by radiation-resistant material.

The persistent current in HTS coils could be induced by an additional copper coil [11]. The primary copper coil works for a short period. After the persistent current is induced in the secondary HTS coils, the power supply is disconnected. Another option is to use a removable Magnetizer [15] – [17], as shown in Fig. 6. In this case, a C-type-core Magnetizer induces persistent current in the HTS coil, generating identical stable magnetic fields in both apertures.

The work of the magnetic force during the relative motion of the magnet and Magnetizer is converted into the magnet's stored energy and the corresponding magnetic field.

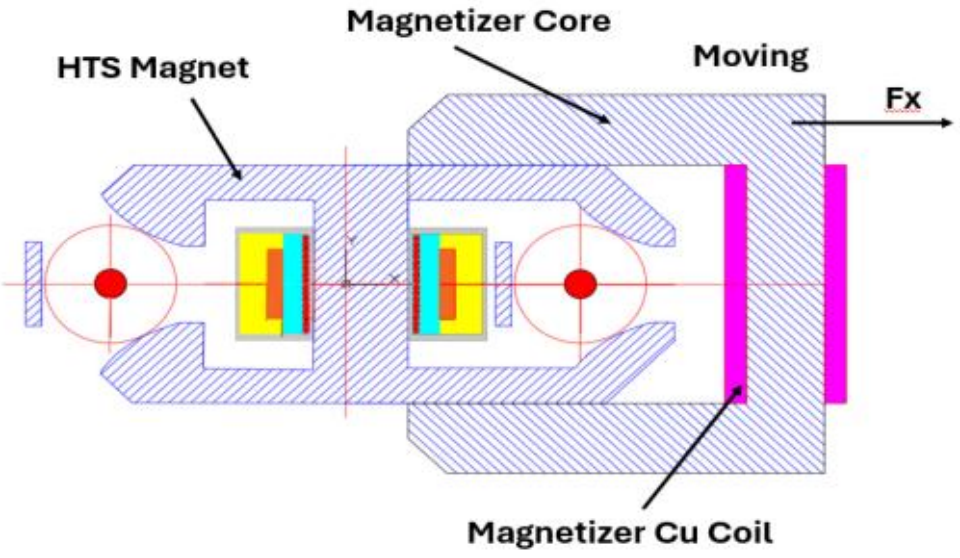

**Fig. 6.** The DCFM with Magnetizer cross-section.

The results of OPERA 3D simulations for Magnetizer motion in the horizontal direction from the initial position dx=0 (see Fig. 6) to the fully removed Magnetizer at dx=30 cm are shown in Fig. 7.

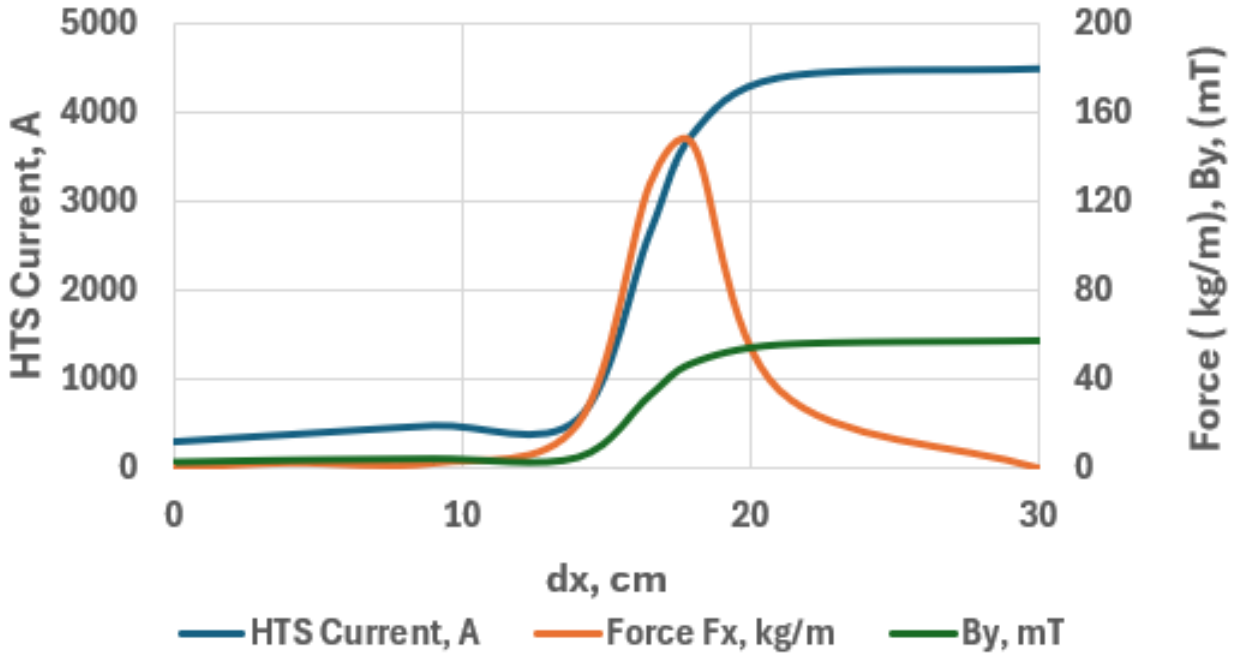

**Fig. 7.** The HTS coil current, aperture center field, and magnetic force in DCFM.

In Fig. 7 the HTS coils carry 4.5 kA at 57 mT, which was initially induced by zeroing the 300 A primary Magnetizer coil total current. The magnetic force has a peak of 146 kg/m at $dx$=18 cm when the Magnetizer magnetically separates from the magnet core. The peak force could be reduced several-fold, as in [13], by moving the Magnetizer vertically. It is possible to make a smoother force distribution during Magnetizer motion by applying demagnetization current in the primary coil. The Magnetizer length could be reduced about 2-3 times because the magnet iron core to generate needed flux is not saturated and shorter Magnetizer could generate it. The number of Magnetizers to energize the whole storage ring depends on the time needed to energize a single magnet. In a conservative scenario, it takes 10 min/magnet, or 20 days for a single Magnetizer and 2900 magnets. For example, with 29 Magnetizers per ring (100 magnets per Magnetizer), energizing the magnets in the string will take 16.7 hours.

## V. MAGNET WITH PRIMARY COIL

The base option is to energize the magnet with an additional copper primary coil (see Fig. 1) for a short time. Cooled to liquid nitrogen ($LN_2$) temperature, it has a resistance 7–8 times lower than at room temperature (high-purity copper).

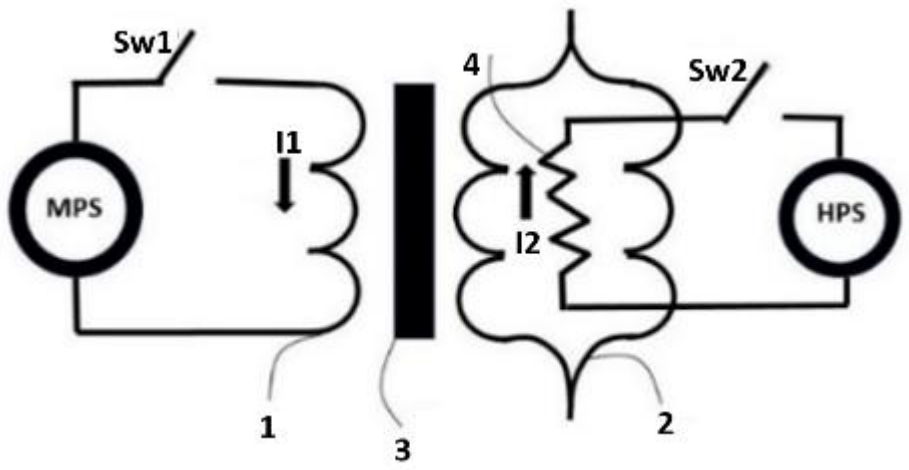

**Fig. 8.** Magnet system schematic. MPS and HPS, main and heater power supplies, respectively; 1, primary winding; 2, secondary HTS coils; 3, magnet core; 4, heater; and Sw, switches.

The energizing cycle (coil cooling, current ramp in the primary coils, heating of the HTS coils, and ramp down to induce the persistent current) takes about 2 min for models [9] – [12] or 10 min for the 24 m long magnet, which should be verified by experiments.

## VI. POSSIBLE COST SAVINGS

One of the most critical parameters for large accelerators is the total project cost, so cost reduction should be considered from the beginning. France has among the lowest costs of electricity in Europe, but the cost has nevertheless increased since the beginning of 2026, reaching 148 $/MWh [23] in November 2026. 35.9 MW is the maximum power at 182.5 GeV; for a run plan of 4, 2, 3 and 5 years at Z, W, H and $t\bar{t}$ the average power is 17.8 MW. Refrigeration of 69.6 km of $LN_2$ cryostat at 2 W/m and 12.5 (electrical W/heat W) takes 1.74 MW. The net electricity saving is then about 16.1 MW, or 19 M$/year (266 M$ over 14 years).

For the DCFM, because of its lower weight, the cost of the iron core will be 42 % lower than in the CDR [2]. The preliminary comparison capital cost of resistive and HTS magnets including iron core, coils, $LN_2$ cryostat, power supplies gave 151 M$ cost saving for the HTS version. This cost estimation is based on 148 $/MWh, HTS cost 100 $/kA-m [24], iron core 5 $/kg, Cu coil 35 $/kg, $LN_2$ cryostat 500 $/m, $LN_2$ 145 $/$m^3$, power supply 0.25 M$/MW. The cost savings are very preliminary. Based on trends the cost of materials and electricity will rise in time but the cost of HTS will be reduced when production increases for the fusion and other applications.

## VII. CONCLUSION

The proposed double aperture combined function magnet based on HTS could save a substantial part of the electrical power for future accelerator storage rings by working in persistent current mode. However, the main driver is the total project cost.

The HTS magnet conceptual design described in this paper reaches about 5 units of field quality without shims; ± 0.01 % needs better pole optimization as a next step. Because its coils are superconducting, the estimated net electricity consumption is lower than for resistive magnets. The estimated savings are 151 M$ in capital cost and 19 M$/year in operating cost.

DCFM has a novel iron-core configuration that generates combined dipole and quadrupole fields. For redundancy, the magnet could have both powering options: the primary Cu coil as the baseline and the Magnetizer as a backup, which could also be used as a dipole field corrector. HTS coils assembled from short-circuited superconducting loops operate in persistent current mode, generating a very stable magnetic field in both magnet apertures.

## ACKNOWLEDGMENTS

The author thanks the US Department of Energy, Fermilab, and CERN teams for supporting this work.

## REFERENCES

[1] "The Large Electron-Positron Collider," 1989-2000, CERN, https://home.cern/science/accelerators/large-electron-positron-collider.

[2] M. Benedikt, A. Blondel, O. Brunner, *et al.*, "FCC-ee: The Lepton Collider: Future Circular Collider Conceptual Design Report Volume 2," Eur. Phys. J. Special Topics 228, (2019) 261-623.

[3] K. Oide, *et al.,* "Design of beam optics for the future circular collider $e^+e^-$ collider rings", Phys. Rev. Accel. and Beams, 19, 111005, 2016.

[4] C. Garcia-Jaimes, *et al.,* "Parameter Space for the Magnetic Design of Nested Magnets in the FCC-ee Arc Cell", IPAC'24, Nashville, TN, USA, May 2024, WEPR11.

[5] C. Garcia-Jaimes, T. Pieloni, L. Riesen-Haupt, M. Seidel and R. Tomas, "Exploring FCC-ee Optics Designs with Combined Function Magnets", *J. Phys. Conf. Ser.*, vol. 2687, no. 2, p. 022007, Jan. 2024.

[6] C. Garcia-Jaimes, T. Pieloni, L. Riesen-Haupt, M. Seidel and R. Tomas, "First FCC-ee lattice design with Nested Magnets", IPAC'24, Nashville, TN, USA, May 2024, WEPR10.

[7] C. Garcia-Jaimes, T. Pieloni, L. Riesen-Haupt, M. Seidel and R. Tomas, "First comparison studies in Dynamic Aperture for Nested Magnets and baseline lattice in the FCC-ee", IPAC'24, Nashville, TN, USA, May 2024, WEPR12.

[8] S. Bussato, S. Mariotto, L. Rossi, "HTS Superferric Combined Function Magnet for the FCC-ee Project", *IEEE Trans. on Applied Superconductivity*, 2026, vol. 36, Issue 3, 4001905.

[9] V. Kashikhin, J. DiMarco, A. Makarov, Z. Mendelson, S. Rabbani, S. Solovyov, D. Turrioni, "High Temperature Superconducting Quadrupole Magnets with Circular Coils," *IEEE Trans. on Applied Superconductivity*, 2019, vol. 29, Issue 5, 4002404.

[10] V. Kashikhin, D. Turrioni, "HTS Quadrupole Magnet for the Persistent Current Mode Operation," *IEEE Trans. on Applied Superconductivity*, vol. 30, NO. 4, JUNE 2020, 4602104.

[11] V. Kashikhin, D. Turrioni, "HTS Dipole Magnet Model for the Persistent Current Operation," *IEEE Trans. on Applied Superconductivity*, vol. 32, NO. 6, SEPTEMBER 2022, 4001504.

[12] V. Kashikhin, D. Turrioni, "HTS Dipole Magnet with Mechanical Energy Transfer in the Magnetic Field," *IEEE Trans. on Applied Superconductivity*, VOL. 33, NO. 5, AUGUST 2023, 4003404.

[13] V. Kashikhin, "Superconducting Magnet System Concept with a Mechanical Energy Transfer in the Magnetic Field," *IEEE Trans. on Applied Superconductivity*, VOL. 33, NO. 5, AUGUST 2023, 3800305.

[14] V. Kashikhin, "HTS Accelerator Magnets Conceptual Design for Future Lepton Colliders," *IEEE Trans. on Applied Superconductivity*, VOL. 34, NO. 5, August 2024, 4605105.

[15] J. Kosa, I. Vajda, A. Gyore, "Application Possibilities with Continuous YBCO Loops Made of HTS Wire," *Journal of Physics-Conference Series*, 234:(3), Paper 032030, 2010.

[16] R. Schauwecker, R. Herzog, R. Tediosi, M. Alessandrini, "Method for Manufacturing a Magnet Coil Configuration Using a Split Band-Shaped Conductor," US Patent 8712489 B2, April 29, 2014.

[17] H. Lee, *et al*., "Design and Fabrication of Permanent Mode Magnet by using Coated Conductor," *Physica C: Superconductivity and its Applications*, vol. 445-448, 2006, pp. 1099-1102.

[18] V. Kashikhin, *et al*., "A New Correction Magnet Package for the Fermilab Booster Synchrotron", Proceedings of the Particle Accelerator Conference, 2005.

[19] C. Garcia, T. Pieloni, L. van Riesen-Haupt, R. Tomas, "Combined function magnets with constant partition numbers lattice for the Future

Circular lepton Collider,” CERN Accelerating News, issue 43, March 2023.

[20] V. Kashikhin, “High Temperature Superconducting Magnet,” US Patent 11,961,664 B2, April 16, 2024.

[21] M. Iio, *et al*., “Investigation of Irradiation Effect on REBCO Coated Conductors for Future Radiation Resistant Magnet Applications,” *IEEE Trans. on Applied Superconductivity*, VOL. 32, NO. 6, September 2022, 6601905.

[22] A. Lechner, *et al*., “FCC-ee radiation shielding,” FCC Week 2024, CERN, https://indico.cern.ch/category/17958/.

[23] TRADING ECONOMICS. France Electricity Price. https://tradingeconomics.com/france/electricity-price (accessed Nov. 2026).

[24] A. Molodyk, D. C. Larbalestier, “The prospects of high temperature superconductors”, Science, vol. 380, no. 6651, 2023.